\documentclass[aps,prl,reprint,floatfix,superscriptaddress,amsmath,amssymb,aps,nofootinbib]{revtex4-2}
\usepackage{amsmath,amssymb,bm,mathtools}
\usepackage{graphicx}
\usepackage{dcolumn}
\usepackage{bm}
\usepackage{mathrsfs}
\usepackage{amsmath}
\usepackage{hyperref}
\usepackage{latexsym}
\usepackage{array}
\usepackage{xcolor}
\usepackage{physics}
\usepackage{color}
\usepackage{multirow}
\hypersetup{colorlinks=true, linkcolor=blue, urlcolor=blue, citecolor=magenta}

\graphicspath{{figures/}}
\newcommand{\Lap}{\Delta_s}
\newcommand{\CofLap}{\widetilde\Delta_s}
\newcommand{\kbar}{\bar\kappa}
\newcommand{\En}{\mathcal E_n}
\newcommand{\Ephi}{\mathcal E_\phi}
\newcommand{\dA}{\,\mathrm dA}
\newcommand{\ds}{\,\mathrm ds}
\newcommand{\dif}{\mathrm d}

\begin{document}

\title{Boundary mechanics and transport laws of multicomponent membranes}

\author{Hao Wu}
\email{wuhao@wiucas.ac.cn}
\affiliation{Zhejiang Key Laboratory of Soft Matter Biomedical Materials, Wenzhou Institute, University of Chinese Academy of Sciences, Wenzhou, Zhejiang 325000, China}

\date{\today}

\begin{abstract}
A multicomponent Helfrich energy acquires physical meaning through its constraints, transport law, and boundary conditions. We formulate these elements in one constitutive-independent variational framework. Conserved surface density gives the dilution law $\delta\rho=-\rho(\nabla_i\xi^i-J\psi)$, the normal coefficient $\mathcal E_{n,\rho}+J\rho\mathcal E_\rho$, and the tangential chemical force $-\rho\nabla_s\mu_{\rm chem}$. This separates material dilution from a fixed composition fraction and global area control from local incompressibility. Joint normal, tangential, and composition variations on a free edge produce four natural conditions for edge moment, normal force, composition flux, and conormal force. The polynomial cofactor retains Gaussian-rigidity contributions at cylindrical and other singular-curvature edges. For an open patch, the pressure-volume variation contains explicit edge terms associated with fixed caps or movable auxiliary surfaces. Uniform sphere and cylinder reductions, composition-multiplier elimination, fixed-total chain rules, and a uniform-dilation identity provide exact algebraic consequences of the augmented energy. A composition-dependent gradient matrix and the internal cofactor line flux connect this boundary mechanics to multicomponent interfaces and domain models.
\end{abstract}

\maketitle

\section{Introduction}
\label{sec:intro}

A membrane energy becomes a physical boundary-value problem only after its constraints, transport law, and boundary conditions are specified. The same Helfrich density can describe different equilibria when area is fixed globally or preserved at every material point, when a composition fraction is fixed at a label or transported with the membrane, and when an edge is clamped or free. For an open membrane, even the meaning of enclosed volume depends on an auxiliary-surface construction. These choices determine measurable forces and moments rather than merely changing notation.

\begin{figure*}[t]
\centering
\includegraphics[width=\textwidth]{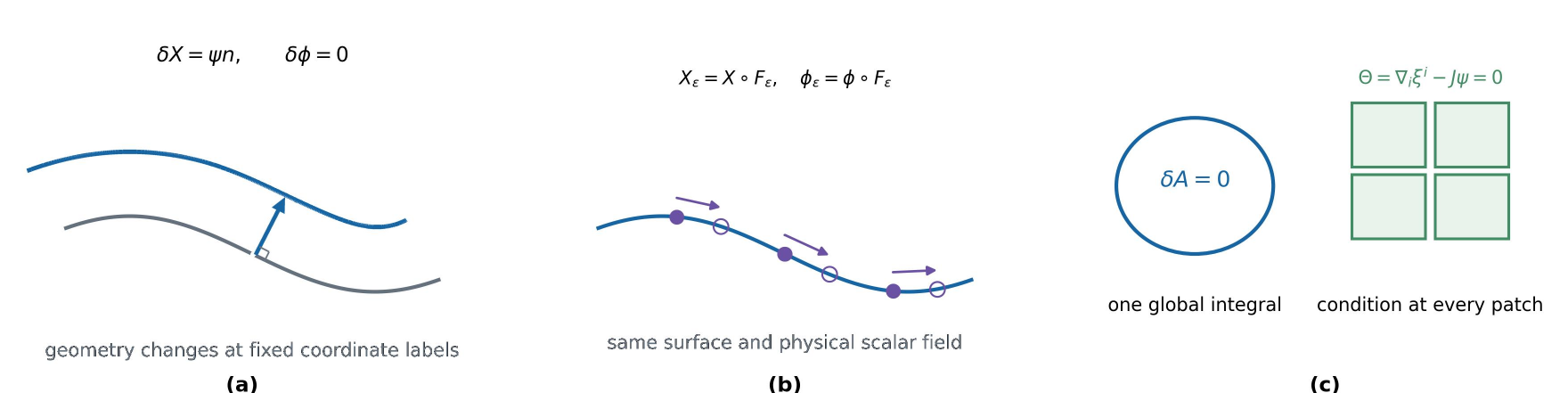}
\caption{Admissible first variations and area constraints. (a) An independent normal displacement changes the geometry while the coordinate composition values are fixed; the arrow is normal to the reference curve. (b) Pulling back both the embedding and the scalar field moves material labels on the same physical surface and leaves the physical state unchanged. (c) Global area preservation is one integral condition, whereas local area preservation imposes $\nabla_i\xi^i-J\psi=0$ at every material patch. These are different classes of admissible variations, even though they agree after the appropriate constrained first-order equations are imposed.}
\label{fig:constraints}
\end{figure*}

Their importance extends from uniform membranes to composition-dependent systems. General geometric variations supply the bulk shape equations \cite{OuYang1989,Seifert1991,Deserno2015}. Experiments on vesicles and tubes reveal coexisting domains, curvature-dependent sorting, budding, and line-energy effects \cite{Baumgart2003,Roux2005,Sorre2009,JiangPowers2008,KasSackmann1991,Wu2023,Dobereiner1993}. Generalized multicomponent Helfrich models couple these phenomena through composition-dependent material coefficients \cite{Wu2025,Taniguchi1996,Wu2018,Jiang2000,Lowengrub2009}. A complete theory must therefore connect the bulk constitutive law to admissible material motion and boundary work.

The first result of this article concerns density transport. Givli et~al.\ distinguished total molecular density from composition fractions in constraint-preserving membrane variations \cite{Givli2012}. Starting directly from $\delta(\rho\,dA)=0$, we obtain the dilution law $\delta\rho=-\rho(\nabla_i\xi^i-J\psi)$. The transported normal coefficient differs from the fixed-coordinate coefficient by $J\rho\mathcal E_\rho$, and the tangential material force is $-\rho\nabla_s\mu_{\rm chem}$. Equal dilution of all species leaves a fraction unchanged, whereas a fixed total density makes material conservation equivalent to local area preservation. These relations identify precisely when two commonly used variational descriptions coincide.

The second result is a complete free-edge variation with composition-dependent line energy. A Darboux frame separates normal slope, normal position, composition, and conormal position. Their independent coefficients give four natural conditions for the edge moment, normal edge force, composition flux, and conormal edge force. The polynomial cofactor contributes to the moment and to the tangentially differentiated term $\partial_s(G_K\tau_g)$. The formulation remains valid on a cylindrical rim, where the reference Gaussian energy vanishes. General membrane stresses and free-edge variations provide the geometric foundation for this construction \cite{Steigmann1999,CapovillaGuven2002,Capovilla2003,Capovilla2002edge,Tu2003edge}.

The third result concerns open patches and geometric constraints. Normal and tangential variations of $V_\Sigma=\frac13\int_\Sigma X\cdot n\,dA$ produce explicit edge terms. Fixed caps recover the usual swept-volume expression, while a movable auxiliary surface supplies its own volume work. Uniform sphere and cylinder equations provide algebraic reductions with composition-multiplier elimination. Fixed total composition introduces a different chain rule because $\phi=M_0/A$ changes along the radius family. Uniform dilation supplies an independent integral identity containing $3pV$.

The article then connects these boundary laws to multicomponent interfaces. A symmetric composition-dependent gradient matrix determines the chemical equations and a weighted path length between coexisting compositions. The general cofactor formulation of Ref.~\cite{PaperI} supplies the internal Gaussian line flux. Detailed minimization of ternary paths, narrow-interface limits, and domain-shape equilibria are presented in Ref.~\cite{PaperIII}; here they enter only as consequences of transport and boundary mechanics.

The main contribution is therefore a constitutive-independent boundary framework. It assigns each force to a specified admissible variation and each pressure term to a specified enclosure. Analytic disk, cylindrical-rim, uniform-geometry, and dilation calculations determine the signs and normalizations directly. This organization makes constraint and edge terms directly available to analytical membrane models and numerical implementations.

\section{Constraints and material transport}

\label{sec:constraints}

\subsection{Common energy and independent variations}
For reference, write
\begin{equation}
\begin{aligned}
G&=\frac{\kappa(\phi)}2[J-c(\phi)]^2+\kbar(\phi)K+f(\phi),\\
\mathcal F&=\int_\Sigma\left[G+\frac\gamma2|\nabla_s\phi|^2+\lambda-\mu\phi\right]\dA+pV,
\label{eq:functional}
\end{aligned}
\end{equation}
with $f=\sigma+W$. Here $\lambda$ and $\mu$ are Lagrange multipliers enforcing the two fixed totals of the problem: the total area $A=\int_\Sigma\dif A$ and the total composition $M_0=\int_\Sigma\phi\,\dif A$.  The augmented density is $G+\gamma|\nabla_s\phi|^2/2+\lambda-\mu\phi$. The outward-normal convention is $L_{ij}=\bm n\cdot\bm X_{,ij}$, $J=2H$, and $K=\det(L_i{}^j)$. For independent normal, tangential, and coordinate composition variations,
\begin{equation}
\delta\bm X=\psi\bm n+\xi^i\bm e_i,\qquad \delta\phi=\eta,
\end{equation}
the independent composition combination is
\begin{equation}
\zeta=\eta-\xi^i\nabla_i\phi.
\label{eq:zeta}
\end{equation}
The bulk coefficients used below are
\begin{equation}
\begin{aligned}
\Ephi&=G_\phi-\mu-\gamma\Lap\phi,\\
\En&=\Lap G_J+\CofLap G_K+(J^2-2K)G_J+JKG_K \\
&\quad-J(G+\lambda-\mu\phi)+p \\
&\quad+\gamma\left(L^{ij}\phi_i\phi_j-\frac J2|\nabla_s\phi|^2\right).
\end{aligned}
\end{equation}
All free-boundary coefficients are derived before imposing $\Ephi=0$ or $\En=0$.

\subsection{Global area and local area preservation}
The area and composition variations are
\begin{equation}
\begin{aligned}
\delta A&=-\int_\Sigma J\psi\dA+\oint_{\partial\Sigma}\xi_\nu\ds,\\
\delta M 
&=\int_\Sigma(\eta-\xi^i\nabla_i\phi-J\phi\psi)\dA
+\oint_{\partial\Sigma}\phi\xi_\nu\ds.
\end{aligned}
\end{equation}
Holding coordinate values of $\phi$ fixed during a shape variation is therefore not, by itself, a material law that conserves $M$. The multiplier term accounts for the corresponding change in the augmented functional.

Global area preservation imposes only $\delta A=0$. Local area preservation instead requires the pointwise condition
\begin{equation}
\Theta:=\nabla_i\xi^i-J\psi=0.
\label{eq:localarea}
\end{equation}
A local tension field $\lambda_s$ enforcing $\Theta=0$ contributes
\begin{align}
\int_\Sigma\lambda_s\Theta\dA
={}&-\int_\Sigma[(\nabla_i\lambda_s)\xi^i+J\lambda_s\psi]\dA\notag\\
&+\oint_{\partial\Sigma}\lambda_s\xi_\nu\ds.
\end{align}
Its tangential energy-variation coefficient is $-\nabla_i\lambda_s$, corresponding to mechanical force $+\nabla_i\lambda_s$. No such term is produced by a spatially constant global multiplier.

Figure~\ref{fig:constraints} summarizes the independent and transported directions. A joint coordinate pullback of the embedding and scalar field leaves the physical state unchanged. A fixed-label tangential variation, in contrast, changes the physical scalar field unless $\phi$ is uniform or $\Ephi=0$ removes the corresponding first-order coefficient.

\begin{figure*}[t]
\centering
\includegraphics[width=\textwidth]{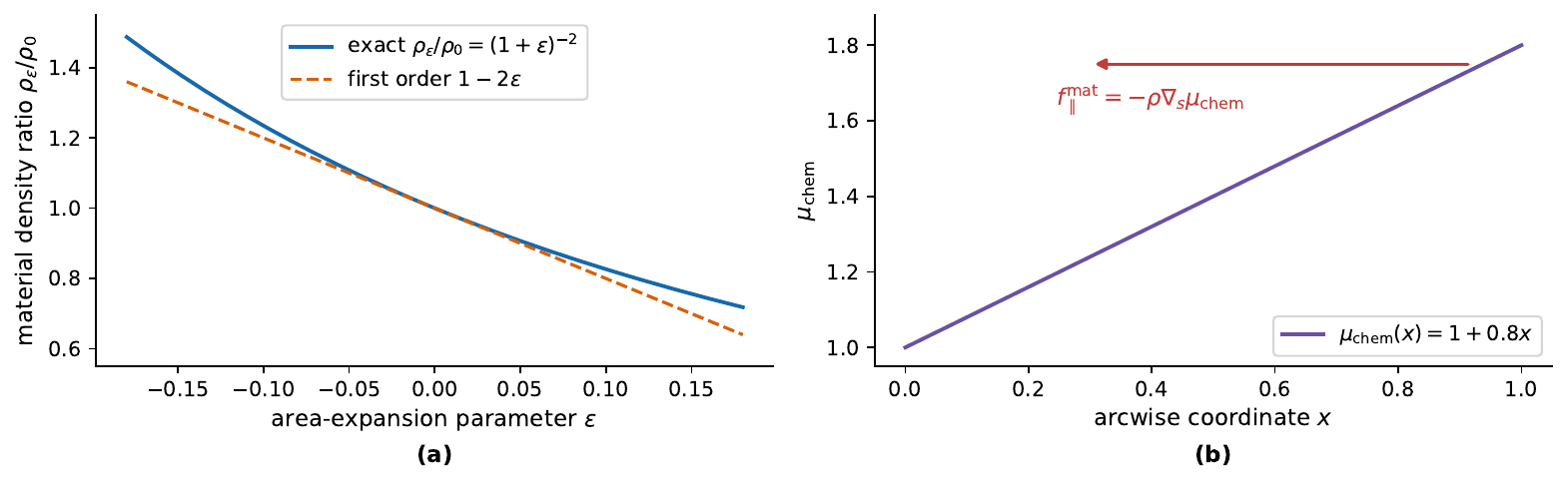}
\caption{Material transport laws. (a) Conservation of $\rho\,\dif A$ under spherical area dilation gives $\rho_\epsilon/\rho_0=(1+\epsilon)^{-2}$, with first-order change $1-2\epsilon$. (b) For the explicitly specified increasing chemical potential $\mu_{\rm chem}(x)=1+0.8x$, the material tangential force $-\rho\nabla_s\mu_{\rm chem}$ points toward decreasing $x$. The disk and cylindrical-rim sign tests are treated analytically in Appendix~\hyperref[app:rims]{A} rather than represented as numerical solutions.}
\label{fig:transport}
\end{figure*}

\subsection{Pressure convention and affine material offsets}
By an affine material offset we mean a re-benchmarking of the energy density, $f(\phi)\mapsto f(\phi)+a+b\phi$; as shown below, such offsets are absorbed by shifts of the multipliers and leave the physics unchanged.
The variable part of the work of the surrounding fluids is
\begin{equation}
-p_{\rm in}V-p_{\rm out}(V_{\rm tot}-V)
=(p_{\rm out}-p_{\rm in})V+\text{constant},
\end{equation}
so $p=p_{\rm out}-p_{\rm in}$. A positive interior excess pressure is $-p$. For a sphere with only constant area tension $\tau$, the normal first-order equation becomes $2\tau/R+p=0$, giving the usual pressure jump.

For homogeneous composition, define the effective area coefficient
\begin{equation}
\tau_*=f(\phi_*)+\lambda-\mu\phi_*.
\end{equation}
Setting $\sigma=\lambda=0$ removes a specified area energy and the global area multiplier, but leaves $W-\mu\phi$ and curvature stresses. That parameter choice alone does not establish that $\tau_*$ vanishes.


More generally, the augmented density contains only the combination
$f+\lambda-\mu\phi$, so the simultaneous shift
\begin{equation}
f\mapsto f+a+b\phi,\qquad
\lambda\mapsto\lambda-a,\qquad \mu\mapsto\mu+b
\label{eq:gauge}
\end{equation}
leaves it pointwise invariant; at fixed area and composition total the added
terms are constants.  Individual offsets are therefore gauge: only the
combination $f+\lambda-\mu\phi$ (and hence $\tau_*$) is physical.  Introducing
the offsets without transforming the multipliers changes the area and
composition coefficients, so a re-benchmarking of the material energy is
absorbed by the control variables $\lambda$ and $\mu$, not by the physics.

\subsection{Conserved surface density}
To distinguish a fraction from an amount per current area, let $\rho$ be a material surface density and write
\begin{equation}
\begin{aligned}
\mathcal L_\rho&=G(J,K,\rho)+\frac{\gamma_d}{2}|\nabla_s\rho|^2+\lambda-\mu_0\rho,\\
\mu_{\rm chem}&=G_{,\rho}-\gamma_d\Lap\rho,\qquad
\mathcal E_\rho=\mu_{\rm chem}-\mu_0.
\end{aligned}
\end{equation}
Here $\gamma_d$ has the dimensions appropriate to the density variable and is not numerically identified with the coefficient for a dimensionless fraction. The constant $\mu_0$ imposes $\mathcal N=\int_\Sigma\rho\dA$.

For an independent-field variation with $h_\rho=\gamma_d\partial_\nu\rho$, the first variation can be written
\begin{equation}
\begin{aligned}
\delta\mathcal F=&\int_\Sigma[\mathcal E_{n,\rho}\psi
+\mathcal E_\rho(\eta-\xi^i\nabla_i\rho)]\dA \\
&+\oint_{\partial\Sigma}[B_n+h_\rho(\eta-\xi^i\nabla_i\rho)
+\mathcal L_\rho\xi_\nu]\ds.
\label{eq:independentdensity}
\end{aligned}
\end{equation}
The normal coefficient $\mathcal E_{n,\rho}$ is evaluated with the coordinate density held fixed.

If each material patch preserves its amount during a displacement,
\begin{equation}
0=\delta(\rho\dif A)\quad\Longrightarrow\quad
\eta=-\rho(\nabla_i\xi^i-J\psi)=-\rho\Theta.
\label{eq:densitytransport}
\end{equation}
Figure~\ref{fig:transport}(a) illustrates this dilution law for a spherical area change; panel (b) shows the tangential chemical force for a specified chemical-potential gradient.
It follows that
\begin{equation}
\eta-\xi^i\nabla_i\rho=J\rho\psi-\nabla_i(\rho\xi^i).
\end{equation}
Substitution into Eq.~\eqref{eq:independentdensity} and one integration by parts give
\begin{equation}
\begin{aligned}
\delta_{\rm mat}\mathcal F
=&\int_\Sigma\left[(\mathcal E_{n,\rho}+J\rho\mathcal E_\rho)\psi
+\rho(\nabla_i\mathcal E_\rho)\xi^i\right]\dA \\
&+\oint_{\partial\Sigma}\big\{B_n+h_\rho[J\rho\psi-\nabla_i(\rho\xi^i)] \\
&+(\mathcal L_\rho-\rho\mathcal E_\rho)\xi_\nu\big\}\ds.
\label{eq:materialvariation}
\end{aligned}
\end{equation}
The trace of $\nabla_i(\rho\xi^i)$ at the edge is retained in the complete variation. If $h_\rho=0$, the boundary density reduces to $B_n+(\mathcal L_\rho-\rho\mathcal E_\rho)\xi_\nu$, before any line energy or auxiliary-surface work is added.

The interior mechanical forces conjugate to material displacement are
\begin{equation}
\begin{aligned}
f_n^{\rm mat}&=-(\mathcal E_{n,\rho}+J\rho\mathcal E_\rho),\\
\bm f_\parallel^{\rm mat}&=-\rho\nabla_s\mathcal E_\rho
=-\rho\nabla_s\mu_{\rm chem}.
\label{eq:materialforces}
\end{aligned}
\end{equation}
At composition equilibrium, $\mathcal E_\rho=0$, the material and fixed-label normal coefficients agree, and the interior tangential chemical force vanishes. Away from that state, the fixed-label tangential identity does not eliminate Eq.~\eqref{eq:materialforces}. For a local energy $g(\rho)$, for example,
\begin{equation}
\nabla_s(g-\rho g')=-\rho\nabla_s g'(\rho),
\end{equation}
which identifies the area-stress form of the same chemical force.

For several transported densities satisfying $\delta\rho_a=-\rho_a\Theta$, the total $\rho_{\rm tot}=\sum_a\rho_a$ has the same dilution law and
\begin{equation}
\delta\left(\frac{\rho_a}{\rho_{\rm tot}}\right)=0.
\end{equation}
A fraction can therefore be an advected scalar while all densities dilute. If the model additionally imposes $\rho_{\rm tot}=n_0$, material conservation requires $\Theta=0$. With variable total density, the species amount is $\int\rho_{\rm tot}\phi\dA$, and the total-density field remains an independent part of the formulation.


\section{Complete free-edge first variation}
\label{sec:freeedge}

\subsection{Boundary frame and unreduced work}
Let $\partial\Sigma$ consist of smooth closed curves. At an edge, $\bm t$ is a unit tangent and $\bm\nu$ is the outward unit conormal within the surface. Define
\begin{equation}
\begin{aligned}
\partial_\nu Q&=\nu^i\nabla_iQ, & \partial_sQ&=t^i\nabla_iQ,\\
k_n&=L_{ij}t^it^j, & k_g&=\bm\nu\cdot\partial_s\bm t,\\
\tau_g&=L_{ij}t^i\nu^j.
\end{aligned}
\end{equation}
The Darboux decomposition is
\begin{equation}
\partial_s\bm t=k_g\bm\nu+k_n\bm n.
\end{equation}
For a planar disk with outward conormal, $k_g=-1/R$. Reversing edge orientation changes $\partial_s$ and $\tau_g$ together and leaves the final conditions unchanged.

The cofactor components in the orthonormal edge frame are
\begin{equation}
\begin{aligned}
C_{\nu\nu}&=J-L_{\nu\nu}=L_{tt}=k_n,\\
C_{\nu t}&=-L_{\nu t}=-\tau_g,\\
\nu_iC^{ij}\nabla_j\psi&=k_n\partial_\nu\psi-\tau_g\partial_s\psi.
\end{aligned}
\end{equation}
The raw normal and composition boundary densities are
\begin{equation}
\begin{aligned}
B_n=&G_J\partial_\nu\psi-\psi\partial_\nu G_J\\
&+G_K\nu_iC^{ij}\nabla_j\psi-\psi\nu_iC^{ij}\nabla_jG_K,\\
B_\phi=&\gamma\partial_\nu\phi\,\eta.
\end{aligned}
\end{equation}
A tangential embedding variation accompanied by $\delta\phi=\xi^i\nabla_i\phi$ is a coordinate pullback. Subtracting that composition variation to obtain fixed composition labels gives
\begin{equation}
B_{\rm tan}=\mathcal L\xi_\nu-\gamma\partial_\nu\phi\,\xi^i\nabla_i\phi,
\end{equation}
where $\mathcal L=G+\lambda-\mu\phi+\tfrac\gamma2|\nabla_s\phi|^2$.

The complete surface contribution before choosing boundary conditions is therefore
\begin{align}
\delta\mathcal F={}&\int_\Sigma[\En\psi+\Ephi\eta
-\Ephi\xi^i\nabla_i\phi]\dA\notag\\
&+\oint_{\partial\Sigma}\left[B_n+\gamma\partial_\nu\phi
(\eta-\xi^i\nabla_i\phi)+\mathcal L\xi_\nu\right]\ds.
\label{eq:completeedge}
\end{align}
The pressure term here presumes either a closed surface or a specified volume construction with no additional allowed edge work. The freely exposed edge considered below has $p=0$; pressure-bearing open patches are treated in \hyperref[sec:openvolume]{Pressure work for an open patch}.

\begin{figure*}[t]
\centering
\includegraphics[width=\textwidth]{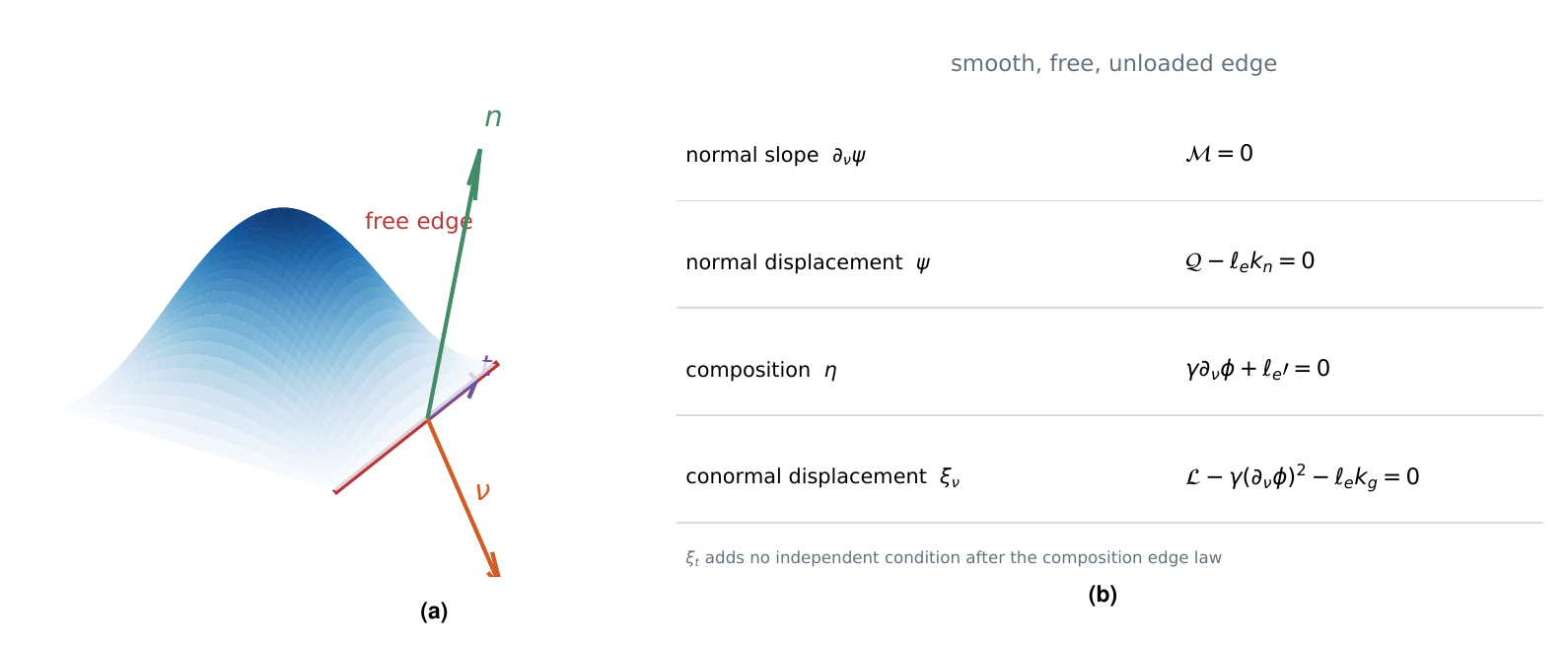}
\caption{Free-edge geometry and independent coefficients. (a) The boundary frame defines $k_n,k_g,\tau_g$ and determines the cofactor flux. (b) Normal slope, normal displacement, independent composition, and conormal edge displacement give four natural conditions. The tangential edge displacement supplies no additional condition once the composition edge law holds. Line energy $\ell_e(\phi)$ is included in each coefficient.}
\label{fig:freeedge}
\end{figure*}

\subsection{Edge moment and normal force}
The tangential derivative in the Gaussian boundary term can be integrated along each closed edge:
\begin{equation}
-\int_{\partial\Sigma}G_K\tau_g\partial_s\psi\ds
=\int_{\partial\Sigma}\partial_s(G_K\tau_g)\psi\ds.
\end{equation}
The normal boundary variation becomes
\begin{equation}
\oint_{\partial\Sigma}B_n\ds
=\oint_{\partial\Sigma}(\mathcal M\partial_\nu\psi+\mathcal Q\psi)\ds,
\end{equation}
where
\begin{equation}
\begin{aligned}
\mathcal M&=G_J+G_Kk_n,\\
\mathcal Q&=-\partial_\nu G_J-\nu_iC^{ij}\nabla_jG_K
+\partial_s(G_K\tau_g).
\end{aligned}
\end{equation}
Expanding the cofactor derivative makes all variable-Gaussian terms visible:
\begin{align}
\mathcal Q
=-\partial_\nu G_J-k_n\partial_\nu G_K
+2\tau_g\partial_sG_K+G_K\partial_s\tau_g.
\end{align}
If a smooth edge is artificially divided into segments, the omitted endpoint expression is $-[G_K\tau_g\psi]_{\rm endpoints}$. Adjacent smooth segments cancel it. Physical corners or endpoints require their own point work or prescribed endpoint variations.

\subsection{Line energy and independent natural conditions}
Add the exposed-edge energy
\begin{equation}
E_e=\int_{\partial\Sigma}\ell_e(\phi)\ds.
\end{equation}
The edge arclength variation is
\begin{align}
\delta(\dif s)
=(\partial_s\xi_t-k_g\xi_\nu-k_n\psi)\ds,
\end{align}
Hence
\begin{equation}
\delta E_e=\int_{\partial\Sigma}
[\ell_e'\eta+\ell_e\partial_s\xi_t-\ell_ek_g\xi_\nu-\ell_ek_n\psi]\ds.
\end{equation}
For a closed edge,
\begin{equation}
\int\ell_e\partial_s\xi_t\ds
=-\int\ell_e'\partial_s\phi\,\xi_t\ds.
\end{equation}
The coefficients of the independent edge variations are therefore
\begin{equation}
\begin{aligned}
\partial_\nu\psi&:\quad \mathcal M,\\
\psi&:\quad \mathcal Q-\ell_ek_n,\\
\eta&:\quad \gamma\partial_\nu\phi+\ell_e',\\
\xi_\nu&:\quad \mathcal L-\gamma(\partial_\nu\phi)^2-\ell_ek_g,\\
\xi_t&:\quad -[\gamma\partial_\nu\phi+\ell_e']\partial_s\phi.
\end{aligned}
\end{equation}
The last coefficient vanishes when the composition edge condition holds. It is the edge form of reparametrization invariance, not a fifth independent equation.

\begin{figure*}[t]
\centering
\includegraphics[width=\textwidth]{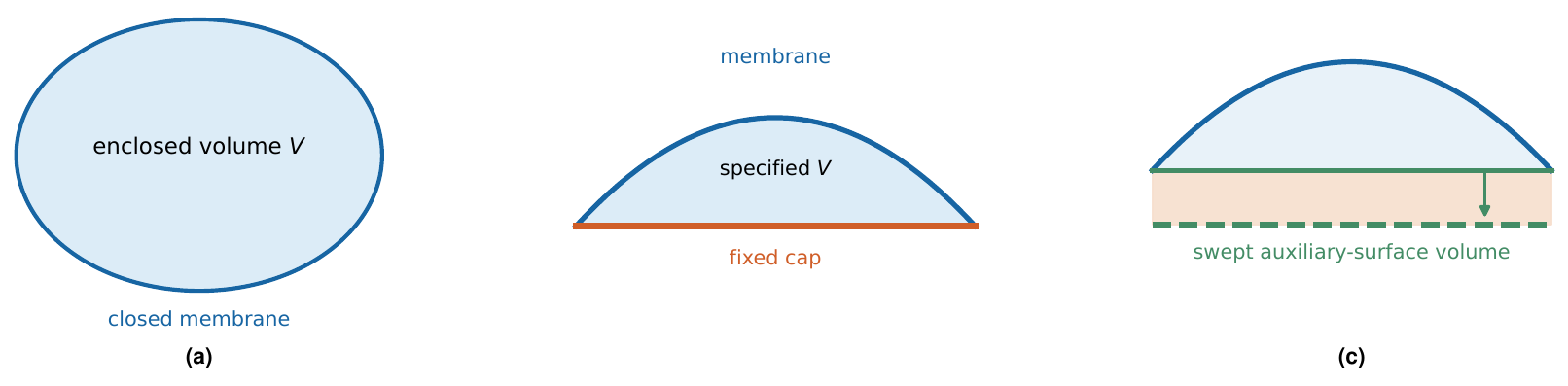}
\caption{Volume constructions for pressure work. (a) A closed surface has an origin-independent enclosed volume. (b) A membrane with fixed caps has $\delta V=\int_\Sigma\psi\dA$ when its membrane edge is fixed. (c) If an auxiliary surface can move, its swept volume is included. Equation~\eqref{eq:openvolume} displays the edge terms that distinguish these constructions.}
\label{fig:openvolume}
\end{figure*}

For a smooth freely exposed edge with no external force or torque,
\begin{equation}
\begin{aligned}
G_J+G_Kk_n&=0,\\
-\partial_\nu G_J-\nu_iC^{ij}\nabla_jG_K
+\partial_s(G_K\tau_g)-\ell_ek_n&=0,\\
\gamma\partial_\nu\phi+\ell_e'&=0,\\
\mathcal L-\gamma(\partial_\nu\phi)^2-\ell_ek_g&=0.
\label{eq:freeconditions}
\end{aligned}
\end{equation}
Figure~\ref{fig:freeedge} summarizes the boundary frame and the four independent edge variations; the tangential displacement adds no further condition once the composition edge law holds.
For the Helfrich density, $G_J=\kappa(J-c)$ and $G_K=\kbar$. The edge moment becomes
\begin{equation}
\mathcal M=\kappa(J-c)+\kbar k_n.
\end{equation}
The normal edge coefficient can likewise be written entirely in terms of geometry and material functions:
\begin{align}
\mathcal Q
=
&-\kappa\partial_\nu J
-(\kappa'Q-\kappa c')\partial_\nu\phi
-\kbar'\nu_iC^{ij}\nabla_j\phi\notag\\
&+\kbar'\tau_g\partial_s\phi+\kbar\partial_s\tau_g.
\label{eq:Qmaterial}
\end{align}
The first line differentiates $G_J$ and $G_K$ before collecting terms. The second line uses
\begin{equation}
\begin{aligned}
\partial_\nu[\kappa(J-c)]
&=\kappa\partial_\nu J+(\kappa'Q-\kappa c')\partial_\nu\phi,\\
\partial_s(\kbar\tau_g)&=\kbar'\tau_g\partial_s\phi+\kbar\partial_s\tau_g.
\end{aligned}
\end{equation}
Equation~\eqref{eq:Qmaterial} separates the geometric derivative of $J$, the composition derivatives of $\kappa,c,\kbar$, and the tangential variation of $\tau_g$.

A constant $\kbar$ disappears from the closed-surface interior normal equation, yet remains in the boundary moment and in $\kbar\partial_s\tau_g$. The topological statement applies to the closed-surface integral, whereas the free-edge coefficients retain this modulus.

\subsection{Fixed, rotation-free, and periodic edges}
A clamped edge fixes its position and tangent plane:
\begin{equation}
\psi=0,\qquad \partial_\nu\psi=0,\qquad \xi_\nu=0.
\end{equation}
The support supplies the reaction force and torque, and the free-edge moment and force conditions are not imposed. A position-fixed but rotation-free edge has $\psi=\xi_\nu=0$ with $\partial_\nu\psi$ free, leaving $\mathcal M=0$. Fixed composition imposes $\eta=0$; freely varied composition retains $\gamma\partial_\nu\phi+\ell_e'=0$.

On paired periodic boundaries, the geometry, scalar fields, and admissible variations agree under the periodic identification, while the outward conormals are opposite. Every full conormal flux therefore cancels between paired faces. Equality of field values alone is not the cancellation argument; the opposite flux orientation is essential.

A natural variational composition condition also differs from a transport no-flux condition. For a fixed surface with conserved diffusion,
\begin{equation}
\widehat\mu=G_\phi-\gamma\Lap\phi,\qquad
\partial_t\phi=\nabla_i(\mathcal D\nabla^i\widehat\mu),\quad \mathcal D>0,
\end{equation}
zero material flux means $\nu_i\mathcal D\nabla^i\widehat\mu=0$. The separate variational condition $\gamma\partial_\nu\phi=0$ concerns the gradient-energy boundary term. At equilibrium $\widehat\mu=\mu$ is constant, so the transport flux vanishes; away from equilibrium the two conditions are not identical.


\section{Pressure work for an open patch}
\label{sec:openvolume}

For a closed surface,

\begin{equation}
V=\frac13\int_\Sigma\bm X\cdot\bm n\dA
\end{equation}
is the enclosed oriented volume. On an open patch, the same integral alone generally depends on the origin and is not an enclosed volume. Under a translation $\bm X\mapsto\bm X+\bm a$, the normal and area element are unchanged, while
\begin{equation}
V_\Sigma\mapsto V_\Sigma+\frac13\bm a\cdot\int_\Sigma\bm n\dA.
\end{equation}
For a closed surface, $\int_\Sigma\bm n\dA=0$ by the divergence theorem. For an open patch, the normal integral need not vanish. The variation below displays the corresponding boundary terms explicitly.

Define
\begin{equation}
V_\Sigma=\frac13\int_\Sigma\bm X\cdot\bm n\dA,\qquad
\bm X_\parallel=\bm X-(\bm X\cdot\bm n)\bm n.
\end{equation}
For a normal displacement,
\begin{equation}
\begin{aligned}
\delta(\bm X\cdot\bm n)&=\psi-\bm X_\parallel\cdot\nabla_s\psi,\\
\nabla_s\cdot\bm X_\parallel&=2+J(\bm X\cdot\bm n).
\end{aligned}
\end{equation}
Substitution and integration of the gradient term give
\begin{align}
\delta V_\Sigma
=\int_\Sigma\psi\dA
-\frac13\oint_{\partial\Sigma}(\bm X\cdot\bm\nu)\psi\ds.
\end{align}
Adding the boundary divergence from a tangential displacement gives the complete formula
\begin{equation}
\delta V_\Sigma=\int_\Sigma\psi\dA
+\frac13\oint_{\partial\Sigma}
[(\bm X\cdot\bm n)\xi_\nu-(\bm X\cdot\bm\nu)\psi]\ds.
\label{eq:openvolume}
\end{equation}
Figure~\ref{fig:openvolume} displays the three volume constructions distinguished by Eq.~\eqref{eq:openvolume}.

\begin{figure*}[t]
\centering
\includegraphics[width=\textwidth]{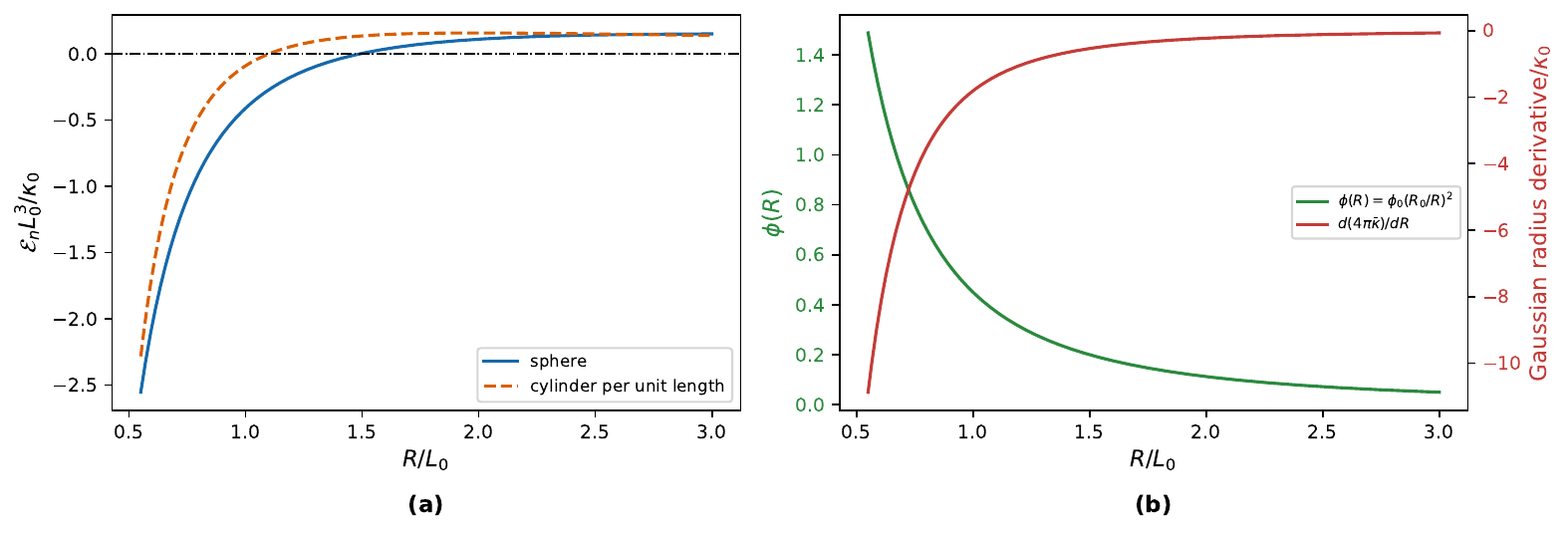}
\caption{Uniform first derivatives under two different control conventions. (a) Sphere and cylinder normal energy derivatives at fixed $\kappa=1$, $c=-0.6$, $\tau=0.2$, and $p=0.03$ in the units stated in the text. (b) At fixed spherical total composition, $\phi(R)=0.45(R_0/R)^2$, so the composition-dependent Gaussian energy has the nonzero radius derivative $-8\pi\phi\kbar'/R$. The plot uses the linear constitutive slope $\kbar'=0.16$ and $R_0=L_0$. No radius root is being selected by these plots.}
\label{fig:uniformfixed}
\end{figure*}

For an open membrane closed by specified auxiliary surfaces, the volume is computed from all pieces together. Matching edge contributions cancel between adjoining pieces, while any allowed displacement of an auxiliary surface contributes its own swept volume. Fixed caps and fixed membrane edges recover $\delta V=\int_\Sigma\psi\dA$. A freely exposed patch requires its cap or contact construction to be specified before a pressure-volume term can be assigned.

For a free exposed edge with pressure work, the volume construction enters the same variation as the edge displacement. The term $pV_\Sigma$ acquires the boundary contributions derived above, and any auxiliary-surface reaction is specified by the selected enclosure.


\section{Uniform geometries, fixed totals, and dilation}
\label{sec:uniform}

\subsection{Sphere and cylinder with uniform composition}
For uniform composition, all spatial derivatives of the material functions vanish. Define

\begin{equation}
\tau=f+\lambda-\mu\phi.
\end{equation}
On a sphere, the composition and normal first-order equations reduce to
\begin{align}
\mu={}&\frac{2\kappa'+\kbar'}{R^2}
+\frac{2(\kappa'c+\kappa c')}{R}
+\frac{\kappa'c^2}{2}+\kappa cc'+f',
\label{eq:spheremu}\\
0={}&p+\frac{2\tau}{R}+\frac{\kappa c^2}{R}+\frac{2\kappa c}{R^2}.
\label{eq:sphereuniform}
\end{align}
At fixed $\phi,\mu,\lambda$, Eq.~\eqref{eq:sphereuniform} is
\begin{equation}
pR^2+(\kappa c^2+2\tau)R+2\kappa c=0.
\end{equation}
On a cylinder,
\begin{align}
\mu={}&\frac{\kappa'}{2R^2}+\frac{\kappa'c+\kappa c'}R
+\frac{\kappa'c^2}{2}+\kappa cc'+f',
\label{eq:cylindermu}\\
0={}&p+\frac\tau R+\frac{\kappa c^2}{2R}-\frac{\kappa}{2R^3},
\label{eq:cylinderuniform}
\end{align}
or
\begin{equation}
pR^3+\left(\tau+\frac{\kappa c^2}{2}\right)R^2-\frac\kappa2=0.
\end{equation}
These expressions also follow from direct differentiation of the uniform energies.

Eliminating $\mu$ with the corresponding composition equation gives
\begin{equation}
\begin{aligned}
0&=pR^3+A_sR^2+B_sR+C_s,\\
0&=pR^3+A_cR^2+B_cR+C_c,
\end{aligned}
\end{equation}
with all coefficients displayed in Appendix~\hyperref[app:elimination]{B}. These are necessary algebraic consequences of the two uniform first-order equations. The differential composition equation has already been reduced by the uniform ansatz; no additional spatial profile is supplied by the radius polynomial.

\subsection{Fixed total composition}
If the total composition $M_0$, rather than the local value $\phi$, is fixed along a uniform shape family,
\begin{equation}
\phi(R)=\frac{M_0}{A(R)},\qquad
\phi'(R)=-\phi\frac{A'}A.
\end{equation}
For $E_0=E_0(R,\phi(R))$ and $\mu=G_\phi$ on the uniform configuration,
\begin{align}
\frac{\dif}{\dif R}(E_0+\lambda A+pV)
=\partial_RE_0+(\lambda-\mu\phi)A'+pV'.
\label{eq:fixedtotal}
\end{align}
This is not the same derivative as varying $R$ with $\phi$ held fixed.

The distinction remains visible for a sphere with composition-dependent Gaussian modulus. Since $\int_\Sigma K\dA=4\pi$ and $A=4\pi R^2$,
\begin{equation}
\frac{\dif}{\dif R}\left[4\pi\kbar(\phi(R))\right]
=-\frac{8\pi\phi\kbar'}R.
\label{eq:fixedtotalgaussian}
\end{equation}
The integral $\int K\dA$ is constant, but $\kbar(\phi(R))$ changes when $M_0$ is fixed. Figure~\ref{fig:uniformfixed} illustrates this derivative for a linear modulus with nondimensional slope $\kbar'=0.16$ when $\kbar$ is measured in $\kappa_0$, with $\phi(R_0)=0.45$ at $R_0=L_0$. The other panel uses the same fixed-coefficient parameters as the direct energy normalization in the companion first-variation article.

\subsection{Uniform dilation of a closed surface}
For $\bm X_s=s\bm X$ with composition labels fixed,
\begin{equation}
\begin{aligned}
\dif A_s&=s^2\dif A, & J_s&=s^{-1}J, & K_s&=s^{-2}K,\\
|\nabla_{s}\phi|_{\Sigma_s}^2&=s^{-2}|\nabla_s\phi|_\Sigma^2,
& V_s&=s^3V.
\end{aligned}
\end{equation}
The complete augmented energy along this family is
\begin{align}
\mathcal F(s)={}&\int_\Sigma\left[\frac\kappa2(J-sc)^2+\kbar K
+\frac\gamma2|\nabla_s\phi|^2\right]\dA\notag\\
&+s^2\int_\Sigma(f+\lambda-\mu\phi)\dA+s^3pV\notag\\
&+\text{constant offsets}.
\end{align}
Therefore
\begin{align}
D_{\rm dil}:=\left.\frac{\dif\mathcal F}{\dif s}\right|_1
={}&\int_\Sigma[-\kappa c(J-c)+2(f+\lambda-\mu\phi)]\dA\notag\\
&+3pV.
\label{eq:dilation}
\end{align}
Every constrained first-order stationary state satisfies $D_{\rm dil}=0$ for this admissible augmented-energy family. The multipliers account for changes of area, composition total, and volume in the trial direction; uniform scaling is not asserted to be simultaneously tangent to every fixed-total constraint surface.

For a freely moving edge, a line energy adds $\int_{\partial\Sigma}\ell_e\ds$ to the left-hand side because edge length scales as $s$. Prescribed supports supply boundary work or reaction forces that enter the physical energy identity. For a periodic tube, the axial period is scaled together with the radial coordinates, as in the direct numerical scale test of the companion article.

\section{Multicomponent interfaces and internal line work}
\label{sec:interfaces}


A composition-dependent gradient matrix endows composition space with a position- and direction-dependent cost (a Riemannian structure with metric $\Gamma_{ab}(\bm\phi)$): different paths between the same two phases can cost different line tensions.  For $n$ independent fractions $\phi_a$ with symmetric positive
$\Gamma_{ab}(\bm\phi)$, the gradient energy
$\frac12\Gamma_{ab}\nabla_i\phi_a\nabla^i\phi_b$ generates, alongside the
single-component terms, the three-index coefficient $A_{abc}$ below.
Independent composition variations give
\begin{align}
\mathcal E_a={}&G_{,a}-\mu_a+\frac12\Gamma_{bc,a}
\nabla_i\phi_b\nabla^i\phi_c
-\nabla_i(\Gamma_{ab}\nabla^i\phi_b),
\label{eq:multiE}\\
\mathcal E_a^{\rm gr}={}&-\Gamma_{ab}\Lap\phi_b
-A_{abc}\nabla_i\phi_b\nabla^i\phi_c,
\nonumber\\*
A_{abc}={}&\frac12(\Gamma_{ab,c}+\Gamma_{ac,b}-\Gamma_{bc,a}).
\label{eq:multiExpanded}
\end{align}
The explicit matrix derivative in the energy and the flux-divergence
derivative are the two structures that assign these path-dependent costs.

At two-phase coexistence, subtracting the common affine tangent defines a nonnegative excess potential $U$. Equipartition along a stationary planar profile gives $\frac12\Gamma_{ab}\phi_a'\phi_b'=U$. Young's inequality then converts the interfacial energy into a weighted path length \cite{CahnHilliard1958,Modica1987},
\begin{equation}
\tau=\inf_{\mathcal P:A\to B}\int_{\mathcal P}
\sqrt{2U}\sqrt{\Gamma_{ab}\,d\phi_a\,d\phi_b}.
\label{eq:pathcost}
\end{equation}
The minimum over paths is essential for several independent fractions. Exact path minimization and the resulting domain-shape response are developed in Ref.~\cite{PaperIII}.

For an internal boundary between domains $A$ and $B$, the cofactor identity gives the Gaussian-rigidity line work
\begin{align}
\int_\Sigma v\CofLap\kbar_\epsilon\,dA
\longrightarrow{}&\Delta\kbar\int_{\mathcal C}\nu_iC^{ij}\nabla_jv\,ds
\nonumber\\*
={}&\Delta\kbar\int_{\mathcal C}
(k_n\partial_\nu v-\tau_g\partial_sv)\,ds,
\label{eq:weakgaussian}
\end{align}
where $\Delta\kbar=\kbar_A-\kbar_B$ and $\bm\nu$ points out of $A$. The first term is a line bending moment and the second contributes a normal line force after integration along a closed interface. This internal expression shares its geometric kernel with the general first variation of Ref.~\cite{PaperI} and with the free-edge conditions derived above. It supplies the Gaussian contribution to the transmission conditions used in Ref.~\cite{PaperIII}.

\section{Discussion}
\label{sec:discussion}

The transport results distinguish material dilution from compositional change. A normal displacement alters area and hence the density of a conserved material patch. This geometric fact produces the $J\rho\mathcal E_\rho$ contribution to the normal coefficient. A spatially varying chemical potential produces the tangential chemical force. Fractions remain unchanged under equal dilution, so replacing independent densities by a fraction is a constitutive choice with explicit consequences for admissible variations.

The four free-edge conditions provide the corresponding boundary mechanics. The edge moment contains $G_J+G_Kk_n$, and the normal coefficient contains $\partial_s(G_K\tau_g)$ in addition to the mean-curvature and line-energy contributions. Composition-dependent line energy adds $\ell_e'$ to the composition condition and modifies the conormal force. Direct disk and cylindrical-rim energies fix the signs independently. These expressions make Gaussian-rigidity effects available at exposed edges even when their bulk algebraic terms cancel.

The open-volume calculation assigns pressure work to a geometric enclosure. This is essential for open membranes and for periodic cells with specified end planes. Fixed caps, fixed membrane edges, and movable auxiliary surfaces form different admissible families.

Uniform dilation supplies exact scaling relations: area and composition-gradient area energies scale as $s^2$, total and Gaussian curvatures scale as $s^{-1}$ and $s^{-2}$, and volume scales as $s^3$. Their combination gives the identity in Eq.~\eqref{eq:dilation}, including the $3pV$ term. The sphere, cylinder, fixed-total, and dilation relations connect radius, composition multipliers, total amount, and pressure through exact constitutive-independent scaling laws. The explicit fixed-total chain-rule coefficients are recorded in Appendix~\hyperref[app:fixedtotal]{C}.

The multicomponent interface equations use the same variational logic. Matrix derivatives change the chemical balance, while the weighted composition metric determines line tension. The cofactor line flux gives the Gaussian-rigidity contribution at an internal boundary. Ref.~\cite{PaperI} establishes the underlying first variation and cylindrical Gaussian response. Ref.~\cite{PaperIII} uses those kernels to solve a globally minimizing ternary path and a coupled domain-shape problem. The present article instead establishes the transport and boundary conditions required to formulate such problems consistently.

\section{Conclusions}
\label{sec:conclusions}

We have constructed a constraint- and transport-consistent first variation for multicomponent Helfrich membranes. Its main results are the conserved-density force coefficients, four independent free-edge conditions with line energy, the open-patch volume boundary terms, and exact uniform-geometry and dilation identities. Each result follows from an explicitly stated admissible variation and remains valid for general smooth material functions.

The formulation separates global area control from local incompressibility and a fixed fraction from a transported density. It retains Gaussian-rigidity contributions at free and internal boundaries through the polynomial cofactor. Disk, cylindrical-rim, sphere, cylinder, and dilation calculations provide direct normalizations for implementation and analysis.

Together with the general cofactor equations of Ref.~\cite{PaperI} and the interface and domain-shape results of Ref.~\cite{PaperIII}, this work supplies the boundary thermodynamics of a unified multicomponent membrane framework. Its physical content is the assignment of material forces, edge moments, composition fluxes, and pressure work to well-defined geometric and thermodynamic controls.

\section*{Acknowledgment}
This work is supported by the General Program of National Natural Science Foundation of China under Grant No.~12374210, the open research fund of Songshan Lake Materials Laboratory No.~2023SLABFN20, and the startup fund No.~WIUCASQD2022005 from the Wenzhou Institute, University of Chinese Academy of Sciences.


\appendix
\renewcommand{\thesection}{\Alph{section}}
\setcounter{section}{0}
\renewcommand{\theequation}{\Alph{section}.\arabic{equation}}
\renewcommand{\theHequation}{\Alph{section}.\arabic{equation}}
\renewcommand{\thefigure}{\Alph{section}.\arabic{figure}}
\renewcommand{\theHfigure}{\Alph{section}.\arabic{figure}}

\setcounter{section}{1}
\setcounter{equation}{0}
\section{Appendix A: Direct disk and cylindrical-rim calculations}
\label{app:rims}

For a planar disk with area energy $\tau\pi R^2$ and edge energy $2\pi\ell_eR$,
\begin{equation}
E(R)=\tau\pi R^2+2\pi\ell_eR,\qquad k_g=-1/R.
\end{equation}
The conormal coefficient is $\tau-\ell_ek_g=\tau+\ell_e/R$. Multiplication by the circumference gives
\begin{equation}
2\pi R(\tau+\ell_e/R)=2\pi R\tau+2\pi\ell_e=E'(R),
\end{equation}
which fixes the sign of the line-energy contribution to the conormal edge force.

For a homogeneous reference cylinder of radius $R$, consider $r(z)=R+\epsilon\psi(z)$ on a finite interval $[z_-,z_+]$. At first order,
\begin{equation}
\begin{aligned}
\dif A&=2\pi(R+\epsilon\psi)\dif z+O(\epsilon^2),\\
\delta J&=\psi''+\frac{\psi}{R^2},\qquad
\delta K=-\frac{\psi''}{R}.
\end{aligned}
\end{equation}
Direct variation of the one-dimensional surface energy gives
\begin{equation}
\delta\mathcal F_{\rm surf}
=2\pi\int_{z_-}^{z_+}[(RG_J-G_K)\psi''
+R\En|_{p=0}\psi]\dif z.
\end{equation}
For constant reference coefficients, the derivative term is the endpoint expression
\begin{equation}
2\pi(RG_J-G_K)[\psi'(z_+)-\psi'(z_-)].
\label{eq:cylrimdirect}
\end{equation}
On each circular rim, $k_n=-1/R$, $\tau_g=0$, and $k_g=0$. Thus $\mathcal M=G_J-G_K/R$, with $\partial_\nu\psi=\psi'$ at the upper rim and $-\psi'$ at the lower rim. Multiplication by $2\pi R$ reproduces Eq.~\eqref{eq:cylrimdirect}.

The two rim line energies vary as
\begin{equation}
\delta E_e=2\pi\ell_e[\psi(z_+)+\psi(z_-)].
\end{equation}
Since $-\ell_ek_n=\ell_e/R$, the normal edge coefficient multiplied by both circumferences gives the same result. A homogeneous straight cylinder with positive line tension therefore requires a radial rim reaction if the rim is not freely exposed; the interior normal equation alone does not supply that reaction.

\setcounter{section}{2}
\setcounter{equation}{0}
\section{Appendix B: Composition-multiplier elimination coefficients}
\label{app:elimination}

For the sphere, define
\begin{equation}
\begin{aligned}
a_s&=2\kappa'+\kbar',\\
b_s&=2(\kappa'c+\kappa c'),\\
d&=\frac{\kappa'c^2}{2}+\kappa cc'+f'.
\end{aligned}
\end{equation}
Then Eq.~\eqref{eq:spheremu} is $\mu=a_s/R^2+b_s/R+d$. Substitution into Eq.~\eqref{eq:sphereuniform} gives
\begin{equation}
pR^3+A_sR^2+B_sR+C_s=0,
\end{equation}
where
\begin{equation}
\begin{aligned}
A_s={}&\kappa c^2+2(f+\lambda)-2\phi f'
-\phi\kappa'c^2-2\phi\kappa cc',\\
B_s={}&2\kappa c-4\phi(\kappa'c+\kappa c'),\\
C_s={}&-2\phi(2\kappa'+\kbar').
\end{aligned}
\end{equation}

For the cylinder, define
\begin{equation}
a_c=\frac{\kappa'}2,\qquad b_c=\kappa'c+\kappa c',
\end{equation}
so that $\mu=a_c/R^2+b_c/R+d$. Substitution into Eq.~\eqref{eq:cylinderuniform} gives
\begin{equation}
pR^3+A_cR^2+B_cR+C_c=0,
\end{equation}
with
\begin{equation}
\begin{aligned}
A_c={}&\frac{\kappa c^2}{2}+f+\lambda
-\phi\left(\frac{\kappa'c^2}{2}+\kappa cc'+f'\right),\\
B_c={}&-\phi(\kappa'c+\kappa c'),\\
C_c={}&-\frac{\kappa+\phi\kappa'}2.
\end{aligned}
\end{equation}
All material functions and derivatives are evaluated at the uniform $\phi$. Direct substitution of the two composition equations returns zero residuals, and the same formulas follow from differentiating the uniform energies with $\mu$ eliminated.

\setcounter{section}{3}
\setcounter{equation}{0}
\section{Appendix C: Fixed-total derivative in terms of energy partials}
\label{app:fixedtotal}

Let $E_0(R,\phi)$ be the unaugmented energy of a uniform shape family. At uniform composition,
\begin{equation}
\frac{\partial E_0}{\partial\phi}=A\,G_\phi=A\mu
\end{equation}
when the composition first-order equation holds. With $\phi=M_0/A$,
\begin{align}
\frac{\dif E_0}{\dif R}
=E_{0,R}-\mu\phi A'.
\end{align}
Adding $\lambda A'+pV'$ gives Eq.~\eqref{eq:fixedtotal}. This calculation makes explicit which terms are partial derivatives at fixed $\phi$ and which arise from the changing composition.

For a sphere, $A'=8\pi R$ and $\phi'= -2\phi/R$. Thus
\begin{align}
\frac{\dif}{\dif R}[4\pi\kbar(\phi(R))]
=-\frac{8\pi\phi\kbar'}R.
\end{align}
For a cylinder of fixed length and fixed composition per unit area, the area instead scales as $2\pi RL$; the corresponding family specifies whether the fixed total is assigned to that length or to another specified cell. The numerical radius derivatives in this article use fixed coefficients unless fixed $M_0$ is explicitly indicated.


\end{document}